\documentclass[]{spie}  % default is letterpaper, 10pt, two-side off
\usepackage{amsmath,amsfonts,amssymb}
\usepackage[colorlinks=true,linkcolor=blue,citecolor=blue,urlcolor=blue]{hyperref}
\usepackage{booktabs}
\usepackage{array}
\usepackage{graphicx}
\usepackage{xcolor}

\title{Starlink Takes Flight: High-Bandwidth Communication for Scientific Ballooning}

\author[a]{Emaad Paracha} % ORCID: 0000-0001-5101-7302
\author[b]{Steven J. Benton} % ORCID: 0000-0002-4214-9298
\author[b]{Aurelien A. Fraisse}
\author[e]{Ajay S. Gill} % ORCID: 0000-0002-3937-4662
\author[f]{John W. Hartley}
\author[c]{Bradley Holder}
\author[b]{William C. Jones} % ORCID: 0000-0003-1974-8732
\author[f]{Lun Li} % ORCID: 0000-0002-8896-911X
\author[b]{Thuy Vy T. Luu}
\author[i,k]{Richard Massey} % ORCID: 0000-0002-6085-3780
\author[l]{Jacqueline E. McCleary} % ORCID: 0000-0002-9883-7460
\author[m]{Johanna M. Nagy} % ORCID: 0000-0002-2036-7008
\author[n,a]{C. Barth Netterfield}
\author[h]{Susan F. Redmond} % ORCID: 0000-0002-9618-4371
\author[h]{Jason D. Rhodes} % ORCID: 0000-0002-4485-8549
\author[f]{L. Javier Romualdez}
\author[l]{Sayan Saha}
\author[i]{J\"urgen Schmoll} % ORCID: 0000-0001-5612-7535
\author[o,b]{Philippe Voyer} % ORCID: 0009-0008-5546-890X

\affil[a]{Department of Physics, University of Toronto, Toronto, ON, Canada}
\affil[b]{Department of Physics, Princeton University, Princeton, NJ, USA}
\affil[c]{University of Toronto Institute for Aerospace Studies (UTIAS), Toronto, ON, Canada}
\affil[d]{Department of Physics, California Institute of Technology, Pasadena, CA, USA}
\affil[e]{NRC Herzberg Astronomy and Astrophysics Research Centre, Victoria, BC, Canada}
\affil[f]{StarSpec Technologies Inc., Ayr, ON, Canada}
\affil[g]{Laboratoire d'Astrophysique, EPFL, Versoix, Switzerland}
\affil[h]{Jet Propulsion Laboratory, California Institute of Technology, Pasadena, CA, USA}
\affil[i]{Institute for Computational Cosmology, Department of Physics, Durham University, Durham, UK}
\affil[k]{Centre for Extragalactic Astronomy, Department of Physics, Durham University, Durham, UK}
\affil[l]{Department of Physics, Northeastern University, Boston, MA, USA}
\affil[m]{Department of Physics, Case Western Reserve University, Cleveland, OH, USA}
\affil[n]{David A. Dunlap Department of Astronomy and Astrophysics, University of Toronto, Toronto, ON, Canada}
\affil[o]{Department of Mechanical and Aerospace Engineering, Princeton University, Princeton, NJ, USA}

\authorinfo{Send correspondence to Emaad Paracha: E-mail: emaad.paracha@mail.utoronto.ca}

\begin{document}
\maketitle

\begin{abstract}
Scientific balloon missions have long been constrained by limited-bandwidth communications, which restrict real-time telemetry, data transfer, and monitoring. In 2023, the Super-pressure Balloon-borne Imaging Telescope (SuperBIT) became the first scientific balloon mission to successfully integrate and use SpaceX's Starlink, enabling high-speed, low-latency communications from the stratosphere. With Starlink, SuperBIT achieved data-transfer speeds ranging from 1\,Mbps to over 100\,Mbps, with an average file-downlink speed of 16\,Mbps, before the Starlink antenna failed eighteen days into the flight. In this paper we discuss the implementation and performance of Starlink on SuperBIT in detail, covering the engineering challenges, from antenna installation and networking to power and thermal management, and the strategies used to overcome them. We analyse Starlink's performance at mid-latitudes, correlate it with the diurnal thermal environment, and discuss its degradation and eventual failure. Finally, we explore the steps required to make Starlink a standard tool for balloon-borne research and to improve connectivity for future missions such as GigaBIT.
\end{abstract}


\section{INTRODUCTION}
\label{sec:intro}
The Super-pressure Balloon-borne Imaging Telescope (SuperBIT) is a 0.5\,m modified Dall-Kirkham telescope that flies above ninety-nine percent of the atmosphere to obtain wide-field, near-diffraction-limited optical and near-ultraviolet imaging from the stratosphere\cite{romualdez2018,gill2024}. Its 2023 super-pressure flight produced a large scientific dataset, including weak-gravitational-lensing measurements of dozens of merging galaxy clusters, the science case for which has been developed across the collaboration's ``Lensing in the Blue'' series\cite{shaaban2022,mccleary2023,saha2026}. Like every long-duration balloon mission, SuperBIT has historically been limited not by how much data it can acquire but by how much it can return. The science detector produces large image files continuously, while the legacy communication links deliver only tens to a few hundred kilobits per second; the full link set and the operational strategy for using it are described in our companion communications overview\cite{paracha2024}.

In 2023, SuperBIT became the first scientific balloon mission to fly and operate SpaceX's Starlink, transforming what is possible from a balloon\cite{paracha2024}. Where the legacy links delivered a single compressed science image in hours, Starlink delivered files at an average of 16\,Mbps and peaks above 100\,Mbps, turning the downlink from the mission's tightest bottleneck into something close to a real-time connection. This paper recounts how Starlink was integrated and operated on SuperBIT; the engineering problems that had to be solved to fly a consumer satellite terminal in the stratosphere; how it performed; why it ultimately failed after eighteen days; and what the experience implies for making Starlink a routine part of the balloon-borne toolkit, including for SuperBIT's larger successor, GigaBIT\cite{voyer2024}.

\section{THE COMMUNICATION BOTTLENECK}
\label{sec:bottleneck}
SuperBIT's science camera is a 16-bit, 61-megapixel detector taking five-minute exposures, producing science images of roughly 120\,MB each (about 50\,MB compressed)\cite{gill2024}. Table~\ref{tab:links} lists the links available before Starlink, together with the time each would take to deliver a single compressed image\cite{paracha2024}. At the typical rates of the legacy links, the downlink could not keep pace with the camera, so only a curated subset of data could realistically be returned in flight, and full real-time monitoring of the payload was out of reach. As a physical complement, full-resolution data was also recovered from hard drives released by parachute and retrieved on the ground\cite{sirks2023}.

\begin{table}[ht]
\caption{Communication links available to SuperBIT before Starlink, with approximate sustained throughput and the time to deliver one compressed ($\sim$50\,MB) science image. Adapted from the SuperBIT communications overview\cite{paracha2024}.}
\label{tab:links}
\begin{center}
\begin{tabular}{l l l l}
\toprule
\textbf{Link} & \textbf{Protocols} & \textbf{Typical rate} & \textbf{Time for one image} \\
\midrule
Iridium Pilot          & TCP and UDP & 30--80\,kbps (rated 128\,kbps) & $\sim$4 hours \\
TDRSS High Gain        & UDP & 100\,kbps--1\,Mbps (avg.\ $\sim$150\,kbps) & $\sim$1 hour \\
TDRSS Omni             & UDP & $\sim$6\,kbps & $\sim$14 hours \\
Iridium Short Burst    & UDP & 255-byte packets every 15\,min & impractical \\
\bottomrule
\end{tabular}
\end{center}
\end{table}

Two needs drove the search for something better. The downlink system itself had to be robust, because TDRSS High Gain could not be guaranteed at its top rate and the existing data-drop modules needed re-engineering. A high-bandwidth, low-latency link would not only relieve the data backlog but would also enable interactive operations, real-time diagnostics, and rapid response to anomalies, none of which were practical on the legacy links.

\section{ENGINEERING CHALLENGES}
\label{sec:challenges}
Integrating a consumer maritime Starlink terminal onto a stratospheric balloon raised four broad categories of challenge: physical installation, networking, power, and thermal management. We treat each in turn.

\subsection{Installation}
\begin{figure}[ht]
  \centering
  \includegraphics[width=0.98\textwidth]{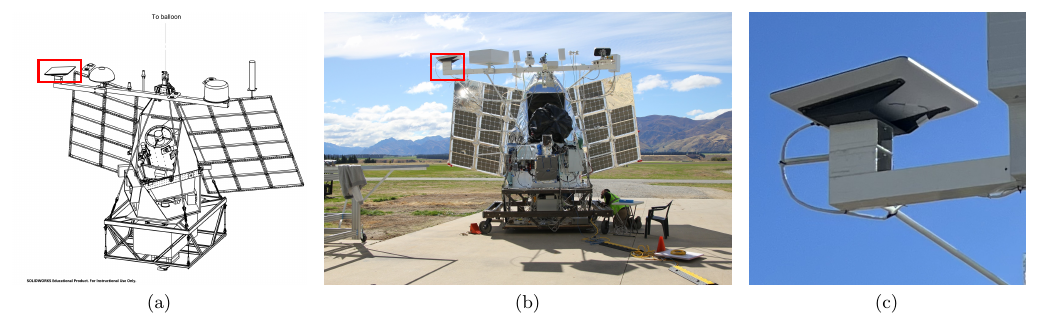}
  \caption{The Starlink antenna on SuperBIT. (a) CAD model of the gondola with the Starlink antenna at the end of the antenna boom (red box). (b) SuperBIT during the 2023 W\=anaka campaign, with the Starlink antenna location marked in red. (c) Close-up of the Starlink Maritime antenna mounted on the boom.}
  \label{fig:install}
\end{figure}

The Starlink antenna (``Dishy'') had to be added to SuperBIT's antenna boom, which had already been cut to measure for the existing antennae. It needed sufficient clearance from the other antennae to avoid radio-frequency interference, and as unobstructed a view of the sky as possible so that it could acquire and track the satellite constellation through its electronically-steered phased array. Fitting the terminal within these mechanical and electromagnetic constraints, late in the integration schedule, was the first hurdle, and it had to be done without compromising the pointing and structural budget of the rest of the gondola\cite{gill2024}. Figure~\ref{fig:install} shows the antenna's position at the end of the boom.

\subsection{Networking: dynamic IPs and CGNAT}
Two networking problems had to be solved before Starlink could be reached at all from the ground. First, the maritime Starlink service did not provide a static public IP address; the assigned address changed roughly every five to six hours, and at irregular intervals. The NASA Operations Control Center (OCC) firewall, however, required the payload's address to be present on an allowlist. Our solution was a lightweight script on the payload that checked its current public address every few seconds and published it through a dynamic-DNS hostname, so that the changing address could always be resolved to a stable name and reconciled with the firewall allowlist without manual intervention.

Second, Starlink places customers behind Carrier-Grade Network Address Translation (CGNAT), a consequence of IPv4 address exhaustion, in which many customers share a pool of public addresses. There are only about $4.3 \times 10^{9}$ ($2^{32}$) possible IPv4 addresses, far fewer than the number of connected devices, which is why providers interpose CGNAT rather than assign every customer a unique public address. Under CGNAT, the ground cannot simply open a connection inward to the payload, because the payload has no directly reachable public address. We solved this with persistent reverse SSH tunnels: the payload initiated outbound connections to a publicly-reachable ground host and held them open, and those tunnels were then used to reach services on the payload from the ground. This converts the unreachable-inbound problem into a reachable-outbound one, which CGNAT permits, and it has the side benefit of keeping all payload-bound traffic inside an authenticated, encrypted channel.

\subsection{Power}
Starlink uses proprietary wiring for the Power-over-Ethernet (PoE) connection between the terminal and its router. Rather than rewire the unit close to launch, we used a third-party PoE injector (DishyPowa) rated for 150\,W, supplying the terminal at 48\,V. The shortage of spare units and the limited time to test made any approach that risked the single flight terminal undesirable, so the lowest-risk power path was preferred. Current draw was monitored throughout the flight; it occasionally dropped below 3\,A without any obvious effect on performance or on the injector. Since the 2023 flight, the Columbia Scientific Balloon Facility (CSBF) has continued to fly DishyPowa or custom PoE injectors depending on the project, and is working on customized versions of the injector.

\subsection{Thermal}
On SpaceX's advice, the terminal was flown without the protective foam enclosure used for other antennae, exposing it directly to the stratospheric thermal environment. At mid-latitudes this meant large diurnal temperature swings, on the order of $+25\,^{\circ}$C during the day to $-35\,^{\circ}$C at night, every twenty-four hours. The terminal's built-in de-icer remained active and drew additional power. Consumer Starlink terminals are designed for terrestrial operation with convective cooling and a far milder temperature range; the stratosphere offers little convective heat transfer and a much wider thermal excursion. As discussed in Section~\ref{sec:failure}, this repeated thermal cycling is the most likely cause of the eventual failure.

\section{THE 2023 SCIENCE FLIGHT}
\label{sec:flight}
SuperBIT launched from Wanaka, New Zealand on 16 April 2023 at 11:42 local time and flew for 45 nights, mostly over the Southern Ocean and over Chile and Argentina, before being terminated over Argentina to avoid drifting over Antarctica\cite{gill2024}. All science data was ultimately recovered, comprising more than five thousand images across sixty-nine unique targets, with complete datasets obtained for thirty of them; these have since supported weak-lensing shape catalogs of thirty merging galaxy clusters\cite{saha2026,sirks2023}. Starlink operated for the first eighteen days of this flight, and during that window it carried the great majority of the over-the-air science and engineering data.

\section{STARLINK PERFORMANCE}
\label{sec:performance}

\subsection{Throughput}
While operational, Starlink transformed the mission's data return. Per-file downlink speeds ranged from about 1\,Mbps to over 100\,Mbps, with an average of 16\,Mbps across all files, one to two orders of magnitude beyond the legacy links\cite{paracha2024}. This made it practical to return full-resolution images at the cadence they were taken and to monitor the payload in something close to real time, a capability that simply did not exist on previous balloon missions.

Over its seventeen operational days Starlink returned 120.6\,GB across 3{,}984 file transfers, roughly 7.5\,GB per day. The per-file speed distribution is strongly skewed: the median transfer ran at 1.8\,Mbps, the 90th percentile at 48\,Mbps, and the fastest single file at 295\,Mbps, with 57\% of transfers below 2\,Mbps and 19\% above 30\,Mbps. Weighted by volume, the average file was delivered at close to 20\,Mbps. For scale, the chunk-based file-downlink system that took over after the failure returned a further 93.3\,GB over TDRSS in the remaining three weeks of the flight\cite{paracha2026}.

\subsection{Performance versus latitude}
Because the flight covered a range of latitudes and longitudes, it offered an opportunity to characterise Starlink throughput as a function of position relative to the constellation's ground-station infrastructure and inter-satellite coverage. This is of particular interest for balloon campaigns, which often fly at high latitudes or over oceans where terrestrial ground-station density is low.

\begin{figure}[ht]
  \centering
  \includegraphics[width=0.95\textwidth]{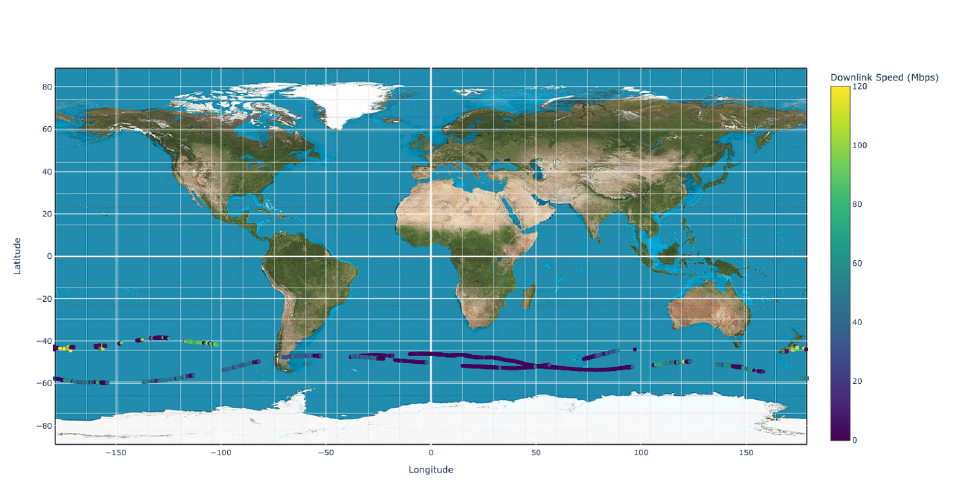}
  \caption{Per-file Starlink downlink speeds along SuperBIT's 2023 flight track. Each point is one file transfer, coloured by the achieved downlink speed. Speeds were highest over and near South America, close to terrestrial gateway infrastructure, and lowest over the mid-Pacific, far from any gateway.}
  \label{fig:map}
\end{figure}

The dependence on longitude is dramatic. Transfers over and near land were consistently the fastest: those over and near South America reached a median of roughly 38\,Mbps, and speeds were similarly strong near Australia and New Zealand. Over the southern Atlantic, Pacific, and Indian Oceans, far from terrestrial gateway infrastructure, speeds were markedly lower, with a median of only about 1.5\,Mbps over the mid-Pacific and extended outages in mid-ocean. At the time of the flight the constellation relied on bent-pipe routing through ground gateways, so throughput closely tracked gateway proximity; the subsequent deployment of inter-satellite laser links should substantially improve mid-ocean and polar performance for future campaigns. Figure~\ref{fig:map} shows the per-file downlink speeds along the flight track.

\subsection{Diurnal behaviour and degradation over time}
The per-file speeds show a clear diurnal structure. Most data was transmitted at night, and the overall performance degraded from one day to the next over the eighteen operational days. Overlaying the downlink speed with the terminal's temperature shows that performance worsened as the terminal heated up during the day: large files transferred slowly in the hours around local sunrise as the terminal warmed, while additional slowdowns coincided with the drops and reconnections that Starlink underwent each day. The router was also observed to degrade in measured performance over the operational period, a trend that preceded the eventual failure.

\begin{figure}[ht]
  \centering
  \includegraphics[width=0.95\textwidth]{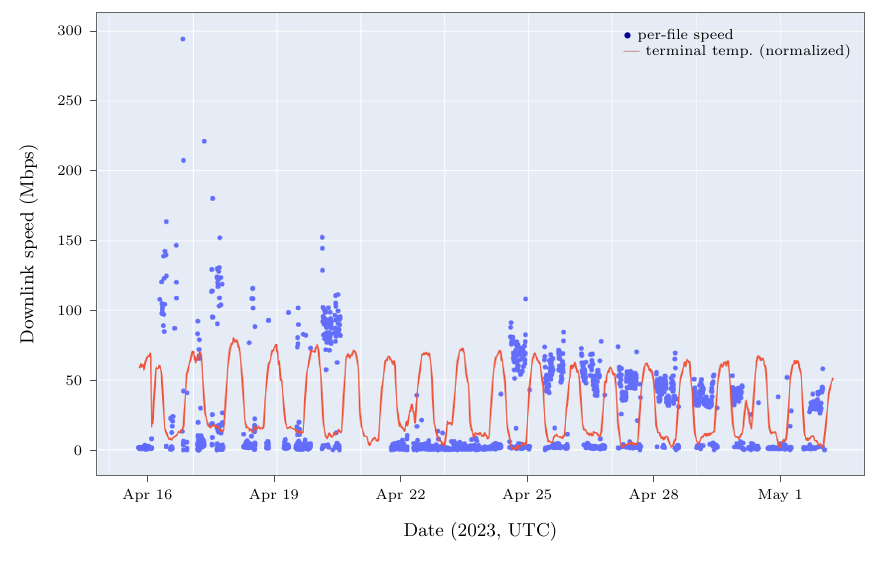}
  \caption{Per-file downlink speeds (blue points) and Starlink terminal temperature (red curve, normalized) over the seventeen operational days. Most data was transferred at night, and the slowest transfers cluster in the hours when the terminal was warm.}
  \label{fig:speedtemp}
\end{figure}

\begin{figure}[ht]
  \centering
  \includegraphics[width=0.95\textwidth]{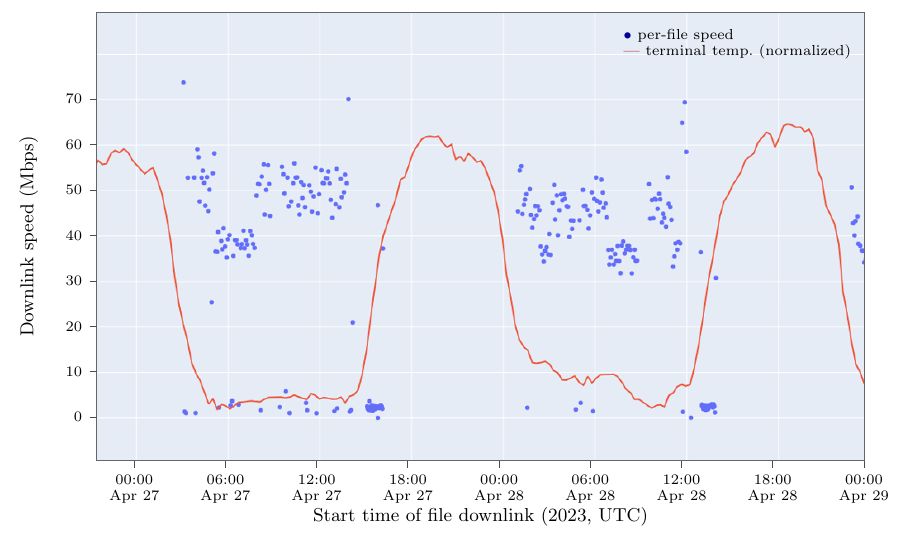}
  \caption{Two representative days and nights (27 to 28 April 2023). Transfers ran at tens of Mbps while the terminal was cold and slowed sharply as it warmed with the rising sun; additional slowdowns coincide with the drops and reconnections Starlink underwent each day.}
  \label{fig:twodays}
\end{figure}

Quantitatively, daily median file speeds ranged from 1.2\,Mbps (day 16) to 39\,Mbps (day 13), dominated by position relative to the gateway network and by the diurnal cycle, with the slowest transfers clustering in the hours around local sunrise as the terminal warmed. The gradual degradation over the operational period can be seen in the speed and temperature overlay of Figure~\ref{fig:speedtemp}, and Figure~\ref{fig:twodays} shows a representative two-day window in which large files transferred slowly while the terminal warmed around local sunrise.

\section{LIKELY CAUSE OF FAILURE}
\label{sec:failure}
\begin{figure}[ht]
  \centering
  \includegraphics[width=0.95\textwidth]{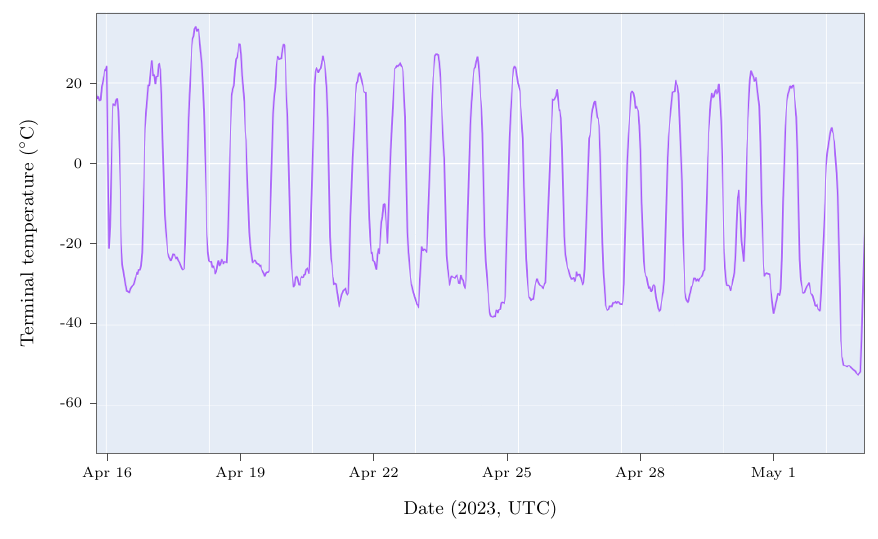}
  \caption{Starlink terminal temperature across the flight, with diurnal swings between roughly $+30$ and $-40\,^{\circ}$C at mid-latitudes and a final cold excursion after the terminal was powered down.}
  \label{fig:temp}
\end{figure}

The Starlink terminal failed eighteen days into the flight. The evidence points to the thermal environment as the most likely cause. The terminal experienced temperature swings of roughly $+35$ to $-35\,^{\circ}$C each day (Figure~\ref{fig:temp}), the router's measured performance degraded over the operational period before failing, and other groups have since reported components that fail to recover on reboot after exposure to very cold temperatures, consistent with what we observed.

The terminal's power behaviour is also informative. The DishyPowa injector was rated for 150\,W at 48\,V; current draw occasionally dropped below 3\,A without any obvious negative effect on performance or on the injector itself. After day eighteen the terminal was powered off, with occasional attempts to revive it, but it then drew only about 1\,A and never returned to service, behaviour consistent with a hardware failure rather than a transient fault.

\section{TOWARD STARLINK AS A STANDARD TOOL}
\label{sec:future}
The SuperBIT experience shows both that Starlink can deliver transformative bandwidth from the stratosphere and what must be solved to make it routine. The thermal environment is the central open problem: a flight-qualified mounting and thermal-management approach is needed so that a terminal survives an entire long-duration flight rather than failing partway through. Power delivery should be standardised, a direction CSBF is already pursuing through its work on customized PoE injectors. The networking workarounds for dynamic IPs and CGNAT, dynamic-DNS publishing and persistent reverse SSH tunnels, are effective and can be packaged as a reusable configuration for future missions. Further studies are needed across a wider range of latitudes and across more flights to build a reliable performance model, and a standardised CSBF Starlink interface would lower the barrier for other payloads. These lessons feed directly into the design of next-generation balloon platforms such as GigaBIT, where high-bandwidth connectivity is assumed from the outset\cite{voyer2024}. Together with an efficient, loss-tolerant file-downlink system for the legacy links that remain as a fallback\cite{paracha2024}, Starlink can shift the design of balloon missions from bandwidth-starved to bandwidth-rich.

Starlink has since flown on a series of scientific balloon missions, summarised in Table~\ref{tab:flights}. GUSTO demonstrated continuous but throughput-limited coverage from Antarctica, where polar geometry constrains the link; HELIX obtained a stable, trouble-free link over the Arctic; HiWinds and SN12 illustrate the failure modes that still matter, antenna placement and power delivery respectively; and a 2025 test flight of the smaller Mini antenna averaged 16.7\,Mbps with the best consistent performance recorded to date. The trajectory across these missions is clear: the integration questions are shifting from whether Starlink can operate in the stratosphere to how to fly it well.

\begin{table}[ht]
\caption{Starlink balloon flight results since SuperBIT.}
\label{tab:flights}
\begin{center}
\footnotesize
\setlength{\tabcolsep}{4pt}
\begin{tabular}{l l l >{\raggedright\arraybackslash}p{2.9cm} l >{\raggedright\arraybackslash}p{3.9cm}}
\toprule
\textbf{Mission (antenna)} & \textbf{Launch} & \textbf{Duration} & \textbf{Location} & \textbf{Peak downlink} & \textbf{Notes} \\
\midrule
SuperBIT (Maritime) & Apr 2023 & 40 days & S.\ mid-latitudes (NZ, global drift) & 100+\,Mbps & This work; 16\,Mbps avg.\ files \\ \midrule
GUSTO (Maritime)    & Dec 2023 & 57 days & Antarctica & 600\,kbps  & Continuous coverage, limited rate \\ \midrule
HELIX (Maritime)    & May 2024 & 6 days  & N.\ Sweden, Arctic drift & 13\,Mbps   & Stable link, no dropouts \\ \midrule
SUNRISE III (Maritime) & Jul 2024 & 6 days & N.\ Sweden, Arctic drift & --       & No performance data available \\ \midrule
HiWinds (Maritime)  & Apr 2025 & 17 days & S.\ mid-latitudes (NZ, global drift) & 1.3\,Mbps  & Antenna placement obstructions \\ \midrule
SN12 (Maritime)     & May 2025 & 9 days  & S.\ mid-latitudes, S.\ Pacific & 3.1\,Mbps  & Power anomaly ended ops day 7 \\ \midrule
Salter test (Mini)  & Aug 2025 & 2 hours & Fort Sumner, New Mexico & 26.1\,Mbps & 16.7\,Mbps avg.; best consistency \\
\bottomrule
\end{tabular}
\end{center}
\end{table}

\section{CONCLUSION}
\label{sec:conclusion}
SuperBIT's 2023 flight demonstrated, for the first time on a scientific balloon, that Starlink can provide high-speed, low-latency communications from the stratosphere, achieving an average file-downlink speed of 16\,Mbps with peaks above 100\,Mbps\cite{paracha2024}. Realising this required solving a chain of practical problems in installation, networking, power, and thermal management, and the eventual thermally-driven failure after eighteen days defines the clearest priority for future work. With flight-qualified thermal and power solutions and a standardised interface, Starlink is poised to become a standard tool for balloon-borne research, fundamentally relaxing the bandwidth constraint that has shaped scientific ballooning for decades and enabling the data-rich operations envisioned for missions such as GigaBIT\cite{voyer2024}.

\acknowledgments
The SuperBIT 2023 science flight could only have been possible with the contribution of many people. The SuperBIT preflight integration campaign took place at the NASA Columbia Scientific Balloon Facility (CSBF) under contract from NASA's Balloon Program Office (BPO). The launch from the Wanaka airport in New Zealand was provided by NASA, and support during the Wanaka campaign was provided by NASA CSBF personnel. The US team acknowledges support from the NASA APRA grant 80NSSC22K0365. Canadian team members acknowledge support from the Canadian Institute for Advanced Research (CIFAR), the Natural Science and Engineering Research Council (NSERC), and the Canadian Space Agency (CSA). A portion of this research was carried out at the Jet Propulsion Laboratory, California Institute of Technology, under a contract with the National Aeronautics and Space Administration (80NM0018D0004). British team members acknowledge support from the Royal Society (grant RGF/EA/180026), the UK Science and Technology Facilities Council (grant ST/V005766/1), and Durham University's astronomy survey fund. The Dunlap Institute is funded through an endowment established by the David Dunlap family and the University of Toronto. Portions of this manuscript were prepared with the aid of generative AI tools; all work, data, and analysis presented are original and the authors’ own. After using this tool/service, the author(s) reviewed and edited the content as needed and take(s) full responsibility for the content of the publication.

%==============================================================================
%  REFERENCES
%==============================================================================
%==============================================================================
%  REFERENCES (numbered, cited in order, SPIE superscript style)
%  To use BibTeX instead: \bibliography{report} \bibliographystyle{spiebib}
%==============================================================================

\end{document}